\documentclass[sigconf]{acmart}

\usepackage{enumitem}
\usepackage{array}
\usepackage{xspace}
\usepackage{acronym}
\newacro{stage}[STAGE]{System-Level Typed Accelerator Graph Environment}
\newacro{ai}[AI]{artificial intelligence}
\newacro{ir}[IR]{intermediate representation}
\newacro{dse}[DSE]{design-space exploration}
\newacro{pe}[PE]{processing element}
\newacro{noc}[NoC]{network-on-chip}
\newacro{cim}[CIM]{compute-in-memory}
\newacro{ppa}[PPA]{power, performance, and area}
\newacro{rtl}[RTL]{register-transfer level}
\newacro{ui}[UI]{user interface}
\newacro{dram}[DRAM]{dynamic random-access memory}
\newacro{npu}[NPU]{neural processing unit}
\newacro{adc}[ADC]{analog-to-digital converter}
\newacro{dac}[DAC]{digital-to-analog converter}
\newacro{eo}[E/O]{electrical-to-optical}
\newacro{oe}[O/E]{optical-to-electrical}
\newacro{mac}[MAC]{multiply--accumulate}
\newacro{mvm}[MVM]{matrix--vector multiplication}
\newacro{ber}[BER]{bit error rate}
\newacro{snr}[SNR]{signal-to-noise ratio}
\newacro{edp}[EDP]{energy--delay product}
\newacro{gemm}[GEMM]{general matrix multiplication}
\newacro{cnn}[CNN]{convolutional neural network}
\newacro{mlp}[MLP]{multilayer perceptron}
\newacro{bert}[BERT]{Bidirectional Encoder Representations from Transformers}
\newacro{gpt}[GPT]{Generative Pre-trained Transformer}
\newacro{json}[JSON]{JavaScript Object Notation}
\newacro{fp16}[FP16]{16-bit floating point}
\newacro{bf16}[BF16]{brain floating point 16}
\newacro{int8}[INT8]{8-bit integer}
\newacro{int4}[INT4]{4-bit integer}
\newacro{id}[ID]{identifier}
\newacro{wdm}[WDM]{wavelength-division multiplexing}

\newcommand{\matchedCaseCount}{47\xspace}
\newcommand{\matchedAccessPairCount}{188\xspace}
\newcommand{\matchedEnergyContractCount}{9\xspace}
\newcommand{\matchedMaxEnergyRelativeError}{2.055\times10^{-16}}

\newcommand{\optoMainConfigCount}{75\xspace}
\newcommand{\optoHybridCycleRatioRange}{2.11\text{--}6.52\xspace}
\newcommand{\optoOneWaveCycleRatioRange}{5.73\text{--}8.77\xspace}
\newcommand{\optoTwoWaveWinCount}{8\xspace}
\newcommand{\optoFourWaveWinCount}{4\xspace}

\newcommand{\systemname}{\acs{stage}\xspace}
\newcommand{\artifacturl}{%
\href{https://github.com/ASPDAC27-STAGEAuthor/stage-anonymous-artifact}%
  {\underline{STAGE Artifact}}}

\copyrightyear{2027}
\acmYear{2027}
\setcopyright{cc}
\setcctype{by}

\acmConference[ASPDAC '27]{32nd Asia and South Pacific Design Automation
Conference}{January 25--28, 2027}{Tokyo, Japan}

\acmBooktitle{32nd Asia and South Pacific Design Automation Conference
(ASPDAC '27), January 25--28, 2027, Tokyo, Japan}

\acmDOI{10.1145/3840404.3848393}
\acmISBN{979-8-4007-2923-2/2027/01}

\begin{document}

\title{A System-Level Typed-Graph Environment for Traceable Cycle-Level Co-Design of Heterogeneous \acs{ai} Accelerators}

\author{Zhen Wu}
\orcid{0009-0005-4644-0903}
\affiliation{%
  \institution{National University of Singapore}
  \city{Singapore}
  \country{Singapore}
}
\email{wuzhen98@nus.edu.sg}

\author{Yue Jiet Chong}
\orcid{0009-0001-7679-4252}
\affiliation{%
  \institution{National University of Singapore}
  \city{Singapore}
  \country{Singapore}
}
\email{jason.yj.chong@nus.edu.sg}

\author{Xuanyao Fong}
\orcid{0000-0001-5939-7389}
\authornote{Corresponding author.}
\affiliation{%
  \institution{National University of Singapore}
  \city{Singapore}
  \country{Singapore}
}
\email{kelvin.xy.fong@nus.edu.sg}

\renewcommand{\shortauthors}{Wu et al.}

\setlength{\emergencystretch}{2em}

\begin{abstract}
System-level accelerator comparisons are difficult to interpret because design knobs that affect execution are strongly correlated.
We present the \acf{stage}, a system-level framework for modeling and evaluating heterogeneous accelerators.
Its component interfaces describe signal domains, data formats, and communication protocols, allowing incompatible connections to be rejected before simulation.
Valid designs execute deterministically, and reported results remain linked to their source components and communication paths.
Across 47 configurations, \systemname reproduces matched Timeloop compute and access counts and Accelergy energy estimates.
Its network model also matches BookSim2 cycle timing in the tested cases.
In an optoelectronic study using identical packet-release traces across designs, \systemname shows that faster local datapaths do not necessarily reduce transport-completion time or interconnect energy after accounting for conversion, queueing, and interface costs.
Our results show that \systemname can reproduce established analytical results while explaining why local improvements do not always translate into system-level gains.
\end{abstract}

\ccsdesc[500]{Hardware~Hardware accelerators}
\ccsdesc[300]{Hardware~Network on chip}
\ccsdesc[300]{Computing methodologies~Modeling and simulation}

\keywords{\acs{ai} accelerators, hardware graphs, cycle-level simulation,
design-space exploration, execution traceability, optical interconnect, co-design}

\maketitle
\acresetall

\section{Introduction}
\label{sec:introduction}

Accelerators with similar peak compute throughput can exhibit different application latencies because mapping, memory hierarchy, interconnect, precision, and component behavior shape data movement and compute inefficiencies.
These factors can shift the bottleneck among compute, memory, communication, conversion, and specialized units.
Aggregate latency and energy show the overall outcome but not which modeled components or communication paths contributed to the difference.

\begin{figure*}[t!]
  \centering
  \includegraphics[width=0.95\textwidth]{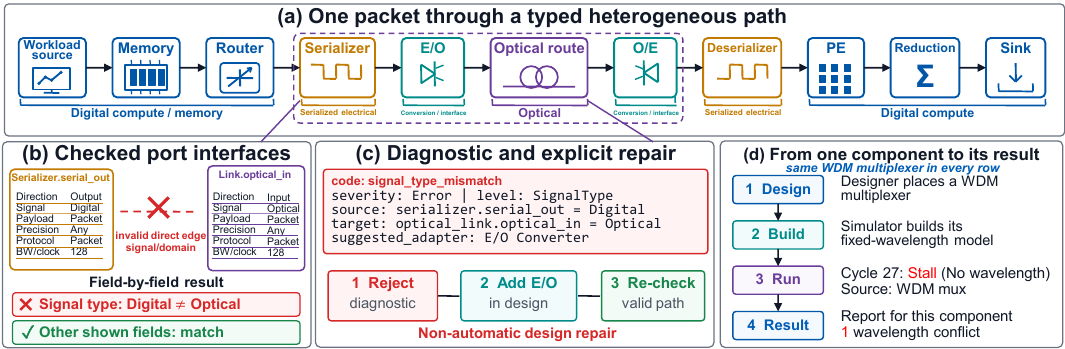}
  \Description{(a) follows one packet through memory, electrical routing, serialization, E/O conversion, an optical route, O/E conversion, compute, and reduction. (b) shows an invalid digital-to-optical connection. (c) shows the diagnostic and the valid path after the designer inserts an E/O converter. (d) follows one WDM multiplexer from the design through its built model and runtime activity to a reported metric.}
  \caption{Typed interface checking and component-to-result tracing in \systemname.}
  \label{fig:motivation}
  \vspace{-10pt}
\end{figure*}

\begin{table*}[t!]
\centering
\caption{Representative accelerator-analysis tool classes and the modeling boundaries relevant to this work. }
\label{tab:related}
\small
\setlength{\tabcolsep}{4pt}
\noindent\makebox[\textwidth][r]{%
  \scriptsize\itshape
  Entries describe native abstractions and modeling scope, not an overall capability ranking.
}
\par\vspace{2pt}
\resizebox{\textwidth}{!}{%
\vspace{-10pt}
\begin{tabular}{lccccc}
\toprule
Tool class & Primary abstraction & Mapping role & Cycle-level contention &
Explicit cross-domain interfaces & Results linked to design \\
\midrule
Timeloop/Accelergy/MAESTRO/ZigZag
  & Analytical schedule and hierarchy & Search/analysis & Limited & Not primary & Not primary \\
SCALE-Sim/STONNE/ONNXim
  & Array or multicore accelerator & Input/configured & Yes & Model-specific & Model-specific \\
BookSim
  & Router/network configuration & Traffic input & Yes & Not primary & Network-local \\
gem5/Aladdin
  & System or pre-RTL execution & Input/configured & Yes & Model-specific & Model-specific \\
Photonic/\ac{cim} domain tools
  & Device, circuit, or link model & Model-dependent & Model-dependent &
  Domain-specific & Model-dependent \\
\systemname
  & Component-based hardware model & Explicit candidates & Yes & Yes & Yes \\
\bottomrule

\end{tabular}
}
\end{table*}

Existing tools address different parts of this problem: analytical frameworks rapidly evaluate schedules, mappings, and memory hierarchies and estimate energy~\cite{timeloop,accelergy,maestro,zigzag}.
Cycle-oriented accelerator simulators model particular machine organizations~\cite{scalesim,stonne,onnxim}.
NoC tools expose routing and contention~\cite{booksim}.
Photonic tools model device and link behavior~\cite{phoenixsim,photonicmodel}.
Hence, evaluating a heterogeneous accelerator often requires several of these tools.
Translating the same candidate across their input languages and abstraction boundaries can change a schedule, unit convention, route, or device assumption.
The resulting metric difference may therefore reflect more than the intended design change.

\systemname addresses this gap by keeping accelerator structure, workload mapping, communication paths, and hardware models in one description.
Using the same description across candidates makes changes to units, routes, and component assumptions explicit.
Before simulation, \systemname checks whether connected components use compatible signals and data formats and reports where conversion is required.
It then executes compute units, memories, electrical and optical links, and converters together under a common cycle-level model.
The simulator measures latency, traffic, contention, and energy across the complete path rather than treating each domain in isolation.
Reported results remain linked to the corresponding components and routes, allowing designers to locate where two candidates differ.

The highlights of this work are as follows:
\begin{enumerate}[leftmargin=*,nosep]
  \item We introduce a single hardware description that keeps the workload, mapping, routes, units, and hardware models fixed unless an experiment explicitly changes them.

  \item We develop a cycle-level simulator that executes compute units, memories, electrical and optical links, and converters together.
  Each latency, traffic, and energy result remains traceable to the components and events that produced it.

  \item We demonstrate a unified validation and co-design methodology. It spans analytical accounting, event-level network timing, heterogeneous transport, and physical and energy models. \systemname supports controlled system comparisons by keeping design structure, execution semantics, and model bindings explicit. 
\end{enumerate}

The rest of the paper is organized as follows.
Section~\ref{sec:related} presents the background and related work.
Section~\ref{sec:methods} defines the design representation, execution model, physical-resource model, and reporting procedure.
Section~\ref{sec:evaluation} describes the evaluation methodology of \systemname, and Section~\ref{sec:results} presents the experimental results.
Section~\ref{sec:limitations} discusses the limitations of \systemname.
Finally, Section~\ref{sec:conclusion} concludes this paper.

\section{Background and Related Work}
\label{sec:related}

Existing accelerator-analysis frameworks can be grouped into three broad abstraction classes.
Analytical tools such as Timeloop~\cite{timeloop}, Accelergy~\cite{accelergy}, MAESTRO~\cite{maestro}, ZigZag~\cite{zigzag}, and Sparseloop~\cite{Sparseloop} analyze schedules, reuse, memory hierarchies, sparsity, or energy using analytical cycle-count and energy-cost models.
Although these tools enable rapid design-space exploration and hardware-metric estimation, their analytical abstractions generally do not expose cycle-level contention in arbitrary accelerator designs.

Cycle-oriented tools model workload execution on accelerators in more detail.
SCALE-Sim~\cite{scalesim} and STONNE~\cite{stonne} target systolic or flexible accelerator organizations.
SCALE-Sim v3~\cite{scalesimv3} additionally evaluates multicore designs, matrix sparsity, and the impact of \ac{dram}.
ONNXim~\cite{onnxim} models multicore \acp{npu} with memory and network contention.
BookSim~\cite{booksim} models router pipelines, buffering, arbitration, and saturation.
Aladdin~\cite{aladdin} and gem5~\cite{gem5} model accelerator and system execution at broader pre-\ac{rtl} abstractions.
Each tool is tied to either an established machine organization or a representation that readily describes the intended design.

RAD-Sim~\cite{radsim} combines SystemC modules with a BookSim NoC for beyond-FPGA devices and supports multi-clock DSE, telemetry, and RTL correlation.
NoCDAS~\cite{nocdas} models DNN execution over a NoC at flit level.
LEGOSim~\cite{legosim} composes chiplet simlets with NoI timing and stall analysis.
Their primary abstractions, however, do not provide a common typed, unit-aware contract spanning compute, memory, electrical and optical transport, and converters.
Cross-domain studies therefore still require external translation, making it harder to keep model bindings fixed or trace runtime differences back to the original design.

Technology-specific frameworks address another dimension of heterogeneous accelerator modeling.
Ptolemy~\cite{ptolemy} composes heterogeneous systems using hierarchical graphs and explicit models of computation.
PhoenixSim~\cite{phoenixsim} models silicon-photonic interconnection networks across physical, network, and system levels. 
Andrulis et al.~\cite{photonicmodel} present architecture-level models for photonic DNN accelerators.
MNSIM~\cite{mnsim}, NeuroSim~\cite{neurosim}, and MICSim~\cite{micsim} study mixed-signal and \ac{cim} designs.
Although these frameworks model specific technologies in detail, they do not combine checked component interfaces, queue and memory service, electrical/optical conversion, workload-derived traffic, and source-linked runtime events in one deterministic execution.
As a result, local device or link improvements cannot be related to system-level latency and energy without translating assumptions between models.

\section{Typed Hardware Graph and Execution Model}
\label{sec:methods}

Comparing heterogeneous accelerator designs requires interface assumptions and model bindings to remain explicit during execution.
\systemname therefore represents each hardware candidate as a typed graph, compiles a validated design into runtime resources linked to its source objects, and evaluates those resources under deterministic current/next-state semantics.
Figure~\ref{fig:motivation} provides a visual overview of this path from design entry to reported results.

\subsection{Checked Component Interfaces}
\label{sec:design-contract}

An experiment in \systemname (also called \systemname experiment) is defined by a hardware graph \(G\), a workload \(W\), a mapping \(Q\), a route-and-release specification \(R\), and a model set \(\mathcal{M}\).
The mapping assigns workload operations and data to hardware; \(R\) gives their ordered resource paths and release/dependency records.
The graph contains components and their hierarchy, ports, directed links, and model parameters.
A port type consists of its direction, signal domain such as \texttt{Digital} or \texttt{Optical}, payload type, precision, and communication protocol.
When a port uses the special precision value \texttt{Any}, validation does not require the connected port to declare the same precision.
Bandwidth in bits/cycle, latency, and clock domain are not part of the port type.
After type checking, these parameters determine the amount of data transferred per cycle, the delay before completion, and the clock domain used during execution.
Component and physical-model parameters retain their units, source, and valid range throughout.

A valid link connects an output or bidirectional port to an input or bidirectional port.
A mismatch in signal domain, payload type, precision, or protocol leads to a validation error.
When a known converter can resolve a mismatch, the diagnostic suggests the adapter without modifying the graph.
The designer must add the conversion explicitly. %
Figure~\ref{fig:motivation}(b)--(c) applies this rule to the Serializer and optical route.
The E/O converter creates two valid links and adds its latency, throughput, and action energy to the simulation.

Beyond individual links, validation checks for fan-out, required ports, route continuity, mapping completeness, parameter ranges, and model availability.
Diagnostics identify the affected object IDs without modifying the design.
The present evaluation assumes one clock domain and asynchronous crossings are outside its scope.

\subsection{Compilation and Traceability}
\label{sec:compilation}

After validation, \systemname expands hierarchical components and instantiates each route.
It normalizes model inputs and binds every component type to an executable kernel.
Physical-model references are bound to characterized parameters.
Missing kernels, models, or parameters with incompatible units stop compilation.
A successful compilation produces an executable graph \(G_S\) and a relation between source and runtime objects:
\begin{equation}
C(G,W,Q,R,\mathcal{M})=(G_S,\Pi),\qquad
\Pi\subseteq O_D\times O_S .
\label{eq:compile}
\end{equation}
Here \(O_D\) and \(O_S\) are the sets of input and runtime objects.
A pair \((o_d,o_s)\in\Pi\) means that runtime object \(o_s\) was built from input object \(o_d\).
The relation is many-to-many.
A single route in the input design can create several runtime queues and channels.
A shared runtime resource can also serve several input objects.
Runtime resources store the IDs of the input objects from which they were built.
Events store runtime-resource IDs and packet or request IDs.
Following an event to its runtime resource and then through \(\Pi\) to the input graph provides component-to-result traceability.
Figure~\ref{fig:motivation}(d) illustrates this path from a source WDM multiplexer through runtime activity to the reported wavelength-conflict count.

\subsection{Deterministic Resource Execution}
\label{sec:resource-execution}

At cycle \(t\), every resource reads the same committed state \(S_t\) and emits requests.
Each target resolves competing requests with a deterministic policy.
All accepted actions become visible together at the next commit:
\begin{equation}
S_{t+1}=\operatorname{Commit}\!\left(
S_t,\operatorname{Resolve}\!\left(
S_t,\operatorname{Request}(S_t)\right)\right).
\label{eq:timing}
\end{equation}
Here \(\operatorname{Request}(S_t)\) collects requests from all runtime resources and records which resource issued each request.
\(\operatorname{Resolve}\) applies each target's declared policy and a fixed tie-breaking rule using only \(S_t\) and the collected requests.
\(\operatorname{Commit}\) publishes all accepted actions together.
No resolver can observe another resolver's update before the commit.
Resource evaluation order therefore cannot change the outcome of a cycle.
A request proposes a resource operation.
An action is a request accepted by its target.
An event is the optional trace record of a committed action.
Completions, released queue slots, and arrivals first become visible in \(S_{t+1}\).
If an operation starts in cycle \(t\) and requires \(d\) cycles, it occupies the resource during cycles \(t,\ldots,t+d-1\).
Its completion first becomes visible in \(S_{t+d}\).

The number of cycles required to serialize \(B_{\mathrm{enc}}\) encoded bits on a link of width \(W_{\mathrm{link}}\) is \(s_{\mathrm{ser}}=\lceil B_{\mathrm{enc}}/W_{\mathrm{link}}\rceil\).
For example, 64b/66b coding turns a 128-bit logical optical packet into 132 encoded bits, so a 128-bit/cycle channel is occupied for two cycles.
If the transfer starts at \(t\), the channel can be reused at \(t+s_{\mathrm{ser}}\).
With a link delay of \(\delta_{\mathrm{link}}\) cycles, the packet becomes eligible for the downstream queue at \(t+s_{\mathrm{ser}}+\delta_{\mathrm{link}}\).
For the selected route lengths, \(\delta_{\mathrm{link}}\) is 1, 5, or 10 cycles.
These delays form a sensitivity stress test rather than a calibrated pipelined-wire model.
Queue waiting is measured separately.

\systemname provides two router kernels with different levels of timing detail.

\paragraph{Packet kernel}
The lightweight input-queued kernel represents each 128-bit packet as one link flit.
It buffers packet records, grants outputs by fixed input priority, and combines route selection with output arbitration.
A blocked packet remains upstream until the downstream queue has space.
This model captures queue and output contention.
It does not model separate route-computation, VC-allocation, switch-allocation, crossbar, or credit-return stages.

\paragraph{Flit/VC kernel.}
The flit/VC kernel represents multi-flit packets and models separate route-computation, VC-allocation, switch-allocation, crossbar-traversal, and credit-return stages.
It also supports multiple routing modes.

Both kernels follow the current/next-state visibility and commit semantics defined in Eq.~\ref{eq:timing}.
Each kernel defines its own routing, buffering, arbitration, and flow-control behavior.

Memory and compute components follow the same cycle rule.
They accept and complete operations according to their configured settings.
Precision is part of both the port interface and the arithmetic model.
A narrower payload changes traffic, serialization, queue occupancy, and memory service.
If two components use different formats, an explicit converter adds latency and action energy.
The compute model independently specifies operand and accumulator precision, rounding, and saturation.

\subsection{Physical and Optoelectronic Models}
\label{sec:physical-instantiation}

A logical link identifies its electrical or optical route, length, capacity, and occupied resources.
Component models supply latency, throughput, area, static power, and action energy with their units and sources.
Let \(N_a(D)\) be the number of completed actions of type \(a\) in run \(D\), and let \(t_D\) be the run duration in seconds:
\begin{equation}
E(D)=\sum_a N_a(D)\epsilon_a+
t_D\sum_{c\in C_{\mathrm{on}}(D)}P_c^{\mathrm{static}}.
\label{eq:energy}
\end{equation}
Here \(\epsilon_a\) is the energy per action.
The run duration \(t_D\) is the simulated cycle count multiplied by the duration of one cycle.
\(C_{\mathrm{on}}(D)\) is the set of components treated as powered for the full run.
Dynamic energy is obtained from committed action counts.
Static energy depends on \(C_{\mathrm{on}}(D)\) and the run duration rather than on individual packets.
The reported evaluation does not model power gating.
Energy is reported separately for compute, memory, electrical network, SerDes, conversion, optical, tuning, laser, and static terms.
Section~\ref{sec:evaluation} states which terms enter each comparison.

Figure~\ref{fig:motivation}(a) illustrates an optical path containing serialization, E/O conversion or modulation, wavelength allocation, optical routing, detection, O/E conversion, and deserialization.
The route loss and received optical power are
\begin{equation}
L_{\mathrm{route}}=\alpha_m\ell+\sum_{k\in\mathcal{K}}n_kL_k,
\qquad P_{\mathrm{rx}}=P_{\mathrm{tx}}-L_{\mathrm{route}},
\label{eq:loss}
\end{equation}
where \(\alpha_m\) is in dB/mm, \(\ell\) is route length in mm, each \(L_k\) is in dB, and \(P_{\mathrm{tx}}\) and \(P_{\mathrm{rx}}\) are in dBm.
\(\mathcal{K}\) covers bends, crossings, couplers, splitters, resonators, and switches.
Receiver margin \(P_{\mathrm{rx}}-P_{\mathrm{sens}}\) is reported as a diagnostic.
It does not change packet timing or delivery and is not used to estimate a technology-calibrated \ac{ber}.

The Serializer applies 64b/66b coding and gearbox delay.
The adjacent link accounts for the transfer of encoded bits.
Wavelength occupancy and release use the same committed-state rule as electrical resources.
If wavelength contention blocks a packet, it remains at the queue head.
The resulting event records the packet and the contended resource.

\subsection{Metrics from Runtime Actions}
\label{sec:trace-attribution}

Each committed action carries its cycle, action type, runtime resource ID, packet or request ID, and a reason code such as output busy or no wavelength.
Counters accumulate action counts, latency, and maxima such as queue occupancy.
Full-trace execution also writes the committed actions to an ordered event log.
Metrics-only execution retains only the counters.
Both modes therefore compute latency and energy from the same runtime actions.

In full-trace execution, each event retains its packet or request ID and runtime-resource ID.
The compilation relation maps that runtime resource back to its source components and routes.
Figure~\ref{fig:motivation}(d) illustrates this chain from a source WDM multiplexer through runtime activity to the wavelength-conflict metric.
This traceability can localize an observed execution difference to particular modeled components or routes.
It does not establish causality or identify a critical path.

\section{Evaluation Methodology}
\label{sec:evaluation}

To evaluate our design, we first compare schedule-derived quantities with Timeloop and energy computed from shared energy-reference tables (ERTs) with Accelergy.
We then compare mapped event cycles from the flit/VC kernel with BookSim2 on selected \(4\times4\) configurations.
The optoelectronic study uses the lightweight packet kernel to compare provisioned transport architectures.
Independent arithmetic checks verify serialization, optical calculations, and cycle timing.
Bounded transport tests exercise backpressure.
Every configuration and validation check is run twice with identical hashed inputs to test deterministic replay.

Table~\ref{tab:cross-tool-coverage} summarizes the abstractions used by \systemname and the specialist workflows relevant to the optoelectronic study.
Cycle Accurate means timing for a specified microarchitecture, whereas Cycle Stepped means discrete resource execution.
Device Model denotes device-, circuit-, or layout-level analysis.
Parameterized Model denotes a model bound to user-provided or sourced parameters.
These labels do not imply numerical equivalence across tools.

\begin{table*}[t]
  \centering
  \caption{Cross-tool abstractions relevant to optoelectronic transport.}
  \label{tab:cross-tool-coverage}
  \vspace{-7pt}
\footnotesize
\setlength{\tabcolsep}{2.2pt}
\renewcommand{\arraystretch}{1.15}
\newcolumntype{Y}[1]{>{\raggedright\arraybackslash}m{#1}}
\newcolumntype{Z}[1]{>{\centering\arraybackslash}m{#1}}
\begin{tabular}{
@{}
Y{0.185\textwidth}
Z{0.075\textwidth}
Z{0.105\textwidth}
Z{0.095\textwidth}
Z{0.095\textwidth}
Z{0.110\textwidth}
Z{0.130\textwidth}
Z{0.140\textwidth}
@{}
}
  \toprule
  \textbf{Workflow} &
  \textbf{Mapping} &
  \textbf{Delay} &
  \textbf{Energy} &
  \textbf{Area} &
  \textbf{Electrical NoC} &
  \textbf{Optical / E--O} &
  \textbf{Integration} \\
  \midrule

  Timeloop + Accelergy~\cite{timeloop,accelergy} &
  Tensor &
  Analytical &
  ERT Model &
  ART Model &
  External &
  External &
  Exported Data \\

  BookSim2~\cite{booksim} &
  Traffic &
  Cycle Accurate &
  Power Model\textsuperscript{*} &
  -- &
  Cycle Accurate &
  -- &
  NoC Only \\

  NeuroSim~\cite{neurosim} &
  CIM &
  Analytical / Device Model &
  Analytical / Device Model &
  Analytical / Device Model &
  -- &
  -- &
  CIM Only \\

  PhoenixSim~\cite{phoenixsim} &
  Network &
  Event Model &
  Device Model &
  Device Model &
  Abstract &
  Device Model &
  Photonic Network \\

  Cadence + Lumerical~\cite{cadence_lumerical_epda} &
  PIC &
  Device Model &
  Device Model &
  Device Model &
  Circuit &
  Device Model &
  E/O Circuit \\

  Manual specialist chain &
  Translated &
  Mixed &
  Mixed &
  Mixed &
  External &
  External &
  Post Processing \\

  \systemname &
  Graph &
  Cycle Stepped / Parameterized Model &
  Parameterized Model &
  Parameterized Model\textsuperscript{\(\dagger\)} &
  Cycle Stepped &
  Cycle Stepped / Parameterized Model &
  Shared Graph \\
  \bottomrule
\end{tabular}

  \vspace{1pt}
  \parbox{0.98\textwidth}{\footnotesize
  \textsuperscript{*}BookSim power modeling is optional.
  \textsuperscript{\(\dagger\)}\systemname area is parameterized but is not evaluated here.
  The reported optoelectronic study uses fixed packet-release traces and the
  lightweight single-flit packet kernel, not the BookSim2-matched flit/VC
  kernel.}
  \vspace{-12pt}
\end{table*}

\begin{figure}[t]
  \centering
  \includegraphics[width=\columnwidth]{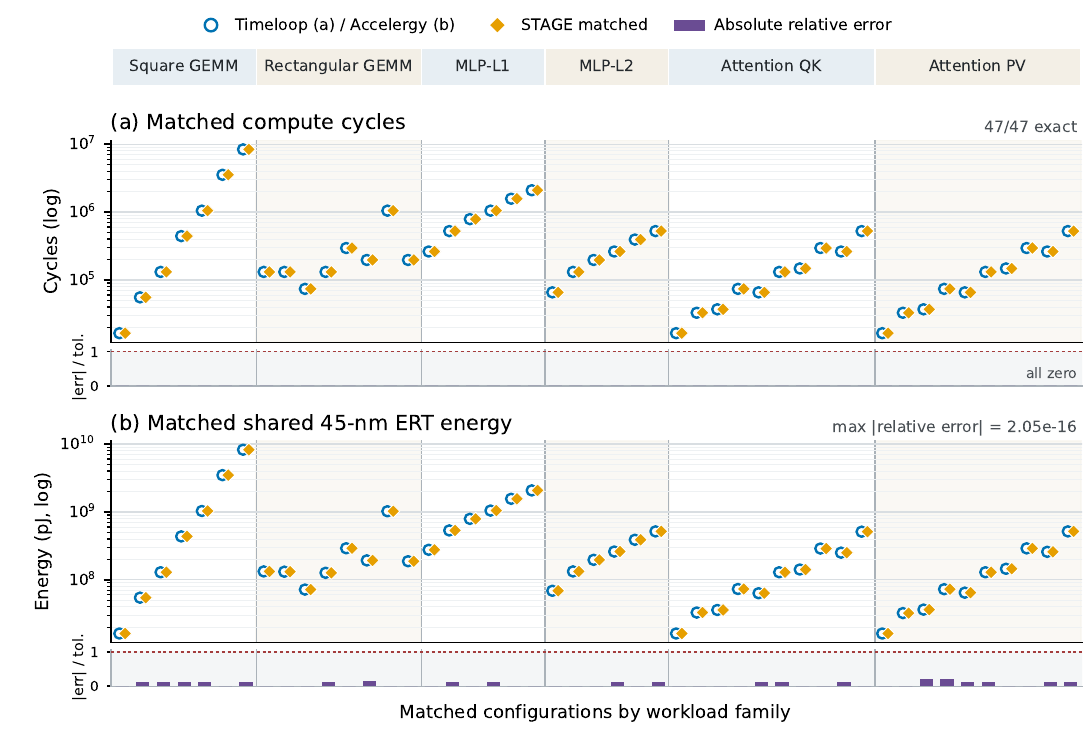}
  \Description{Two indexed paired-marker panels compare STAGE with Timeloop compute cycles and Accelergy shared-ERT energy across 47 configurations.
  Separate error strips show zero or tolerance-scale relative error.}
  \caption{Matched \acs{stage}--Timeloop schedule-derived compute cycles and \acs{stage}--Accelergy shared-ERT energy.}
  \label{fig:matched-tools}
  \vspace{-10pt}
\end{figure}

\begin{figure}[t]
  \centering
  \includegraphics[width=0.9\columnwidth]{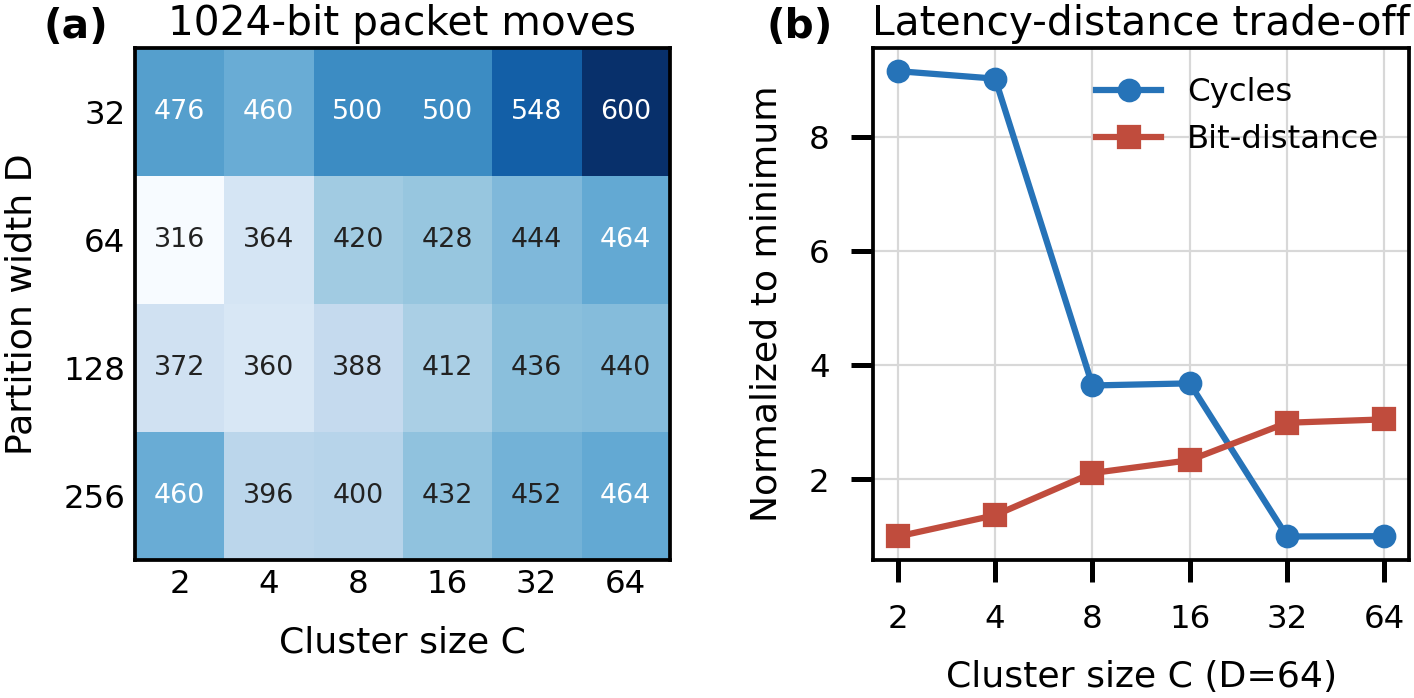}
  \Description{Panel a shows 1024-bit packet moves for 24 partition-width and cluster-size choices.
  Panel b shows that normalized cycles fall while physical bit-distance rises as cluster size increases at partition width 64.}
  \caption{A 24-point \(M=1,K=N=256\) mapping sweep.
  Panel (a) varies partition width \(D\) and cluster size \(C\).
  Panel (b) compares cycles with aggregate bit-distance.}
  \label{fig:mapping}
  \vspace{-18pt}
\end{figure}

\begin{figure}[t]
  \centering
  \includegraphics[width=0.9\columnwidth]{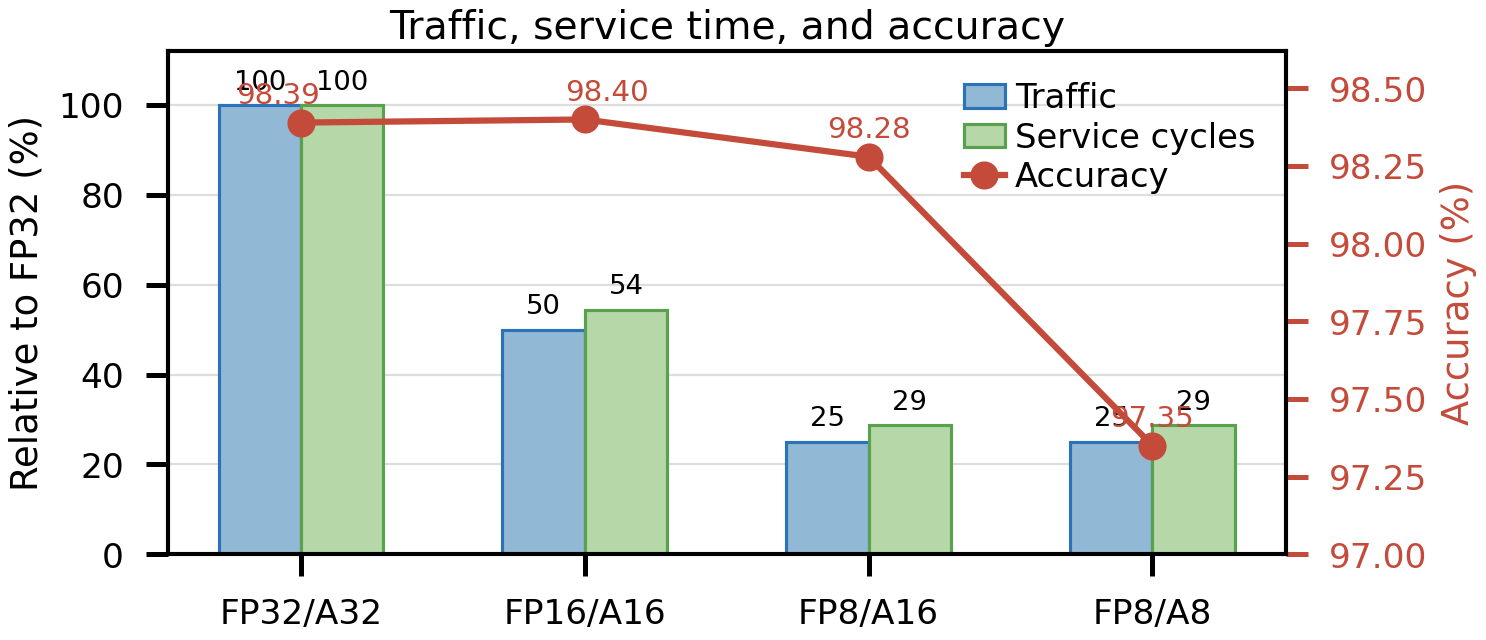}
  \Description{Grouped bars show packetized traffic and modeled data-movement and service cycles relative to FP32 under fixed compute timing.
  A line shows MNIST accuracy for four PE arithmetic profiles.}
  \caption{MNIST packet traffic, data-movement service cycles under fixed compute timing, and functional-model accuracy.}
  \label{fig:mnist-precision}
  \vspace{-15pt}
\end{figure}

\subsection{Matched Specialist Evaluation}
\label{sec:matched-evaluation}

To test import and accounting consistency, we use \matchedCaseCount configurations spanning square and rectangular GEMM, two MLP layers, Attention QK, and Attention PV.
\systemname receives the same workload dimensions, a 16-MAC-per-cycle schedule, Timeloop mapping, hierarchy, action granularities, action counts, and 45-nm ERTs.
Integer MAC, compute-cycle, and \matchedAccessPairCount hierarchy-access values are compared exactly.
Energy comparisons use the same action costs and ERT hashes.
\systemname reports full-system cycles separately because they also include network, memory, conversion, and specialized-unit service.

\subsection{Supporting Mapping and Precision Studies}
\label{sec:supporting-dse}

One supporting study examines 24 combinations of partition width \(D\), cluster size \(C\), and mesh geometry for an \(M=1,K=N=256\) matrix multiplication.
A second evaluates four precision profiles for a fixed LeNet-style checkpoint on all 10,000 MNIST test images~\cite{lecun1998gradient}.
The precision study fixes mapping, sample order, and transport.
Conv/FC layers use \systemname arithmetic, while bias, ReLU, pooling, sequencing, and argmax use a deterministic functional harness.
Because the timing profile does not distinguish accumulator type, the study supports accuracy, traffic, and transport-service claims but not PE-speed or accumulator-energy claims.

\subsection{STAGE-Only Optoelectronic NoC Evaluation}
\label{sec:opto-evaluation}

The optoelectronic evaluation models a \(4\times4\) NoC with 16 fixed endpoints, a 1-ns base cycle, and 128-bit logical packets.
E128 is the 128-bit-link electrical mesh.
O1 uses direct Serializer--E/O--waveguide--O/E--Deserializer paths, whereas O2 and O4 add fixed-allocation WDM mux/demux stages and wavelength-specific interfaces.

H4 combines electrical mesh links with four-wavelength optical express paths.
These candidates are distinct provisioned architectures rather than a one-factor wavelength-capacity sweep.

The source workload and mapping IDs, endpoints, and pre-generated packet release records remain fixed, as confirmed by matching hashes.
Compute and memory are not re-executed during candidate transport replay.
Candidate execution changes transport service, contention, completion, and drain time.

Transport completion refers only to execution and drain within the model.
It does not establish BER closure or manufacturability.
The evaluation applies five workload-derived traces---Attention QK/PV, GEMM, MNIST Conv2 im2col, and a long-distance exchange---at three traffic scales, yielding \optoMainConfigCount workload--scale--architecture cases.
Figure~\ref{fig:optical-results}(d) compares the evaluated O1 and O4 Attention and MNIST routes at lengths of 1, 5, and 10~mm.
We use a route delay of 1~ps/\(\mu\)m as a stress parameter for this sweep.
It is not a calibrated optical propagation constant.
With a 1-ns base cycle, each segment contributes 1, 5, or 10 delay cycles per traversal before queue waiting.

The evaluation measures transport-completion cycles and packet latency together with route loss, receiver margin, and energy.
Separately implemented arithmetic checks reproduce the encoding, serialization, loss, receiver-margin, wavelength-allocation, and energy sums.
All five candidates retain the same 16-router and input-buffer footprint.
Optical candidates bypass selected mesh data paths, but these clocked structures remain in \(C_{\mathrm{on}}\).
The electrical energy analysis applies one DSENT 45-nm action model~\cite{sun2012dsent} to their activity, clock, and leakage.
The optical and SerDes analysis uses sourced low, nominal, and high profiles and counts each link-energy term only once.
We report the combined values as a sensitivity range, not as a tapeout-grade prediction.
\vspace{-10pt}
\section{Experimental Results}
\label{sec:results}

\subsection{Agreement on Matched Specialist Observables}
\label{sec:matched-results}

Across six workload families, \systemname matches Timeloop's MAC and compute-cycle counts for all \matchedCaseCount configurations and all \matchedAccessPairCount hierarchy-access values.
All \matchedCaseCount shared-ERT energy comparisons and \matchedEnergyContractCount single-action checks pass; the largest relative difference, \(\matchedMaxEnergyRelativeError\), is floating-point summation.
Repeat hashes also match.
Figure~\ref{fig:matched-tools} covers only these shared quantities, not equality between the full models.
For GEMM \(256^3\), the matched compute schedule takes 1,048,576 cycles, while explicit memory and network service raise \systemname's total to 2,883,589 cycles.

The separate flit/VC kernel is checked against BookSim2.
Seven one-flit cases cover 869 packets; three multi-flit/VC and four XY/YX or ROMM cases exercise grants, sends, credits, and routing choices.
Each Bernoulli-uniform repeat contains 69 packets and 255 router sends.
For every selected case, the mapped STAGE and BookSim2 event cycles match, and the native repeats reproduce their hashes.
This result applies only to the tested \(4\times4\) contracts, not to the lightweight kernel or unrestricted BookSim2 configurations.

Seven arithmetic and graph tests also match their hand-computed values, including a two-cycle 132-bit transfer and 4.11~dB optical loss.
Two bounded transport tests deliver 4/4 and 8/8 packets; the latter records 82 component stalls.
Figure~\ref{fig:motivation}(d) shows a cycle-27 stall at the WDM multiplexer and links it to the component's wavelength-conflict count.

\subsection{Mapping and Precision Reveal Different Trade-offs}
\label{sec:supporting-results}

In the 24-point sweep in Fig.~\ref{fig:mapping}, the minimum-cycle and minimum-bit-distance candidates differ.
Execution spans 174--1,741 cycles, and aggregate bit-distance spans 138.46--644.73 million bit-\(\mu\)m.
The fastest candidate is \(D=256,C=32\), whereas \(D=64,C=2\) moves the fewest bit-\(\mu\)m.
At \(D=64\), larger clusters reduce cycles but increase bit-distance.

Precision reduction lowers traffic and service cycles but eventually reduces accuracy (Fig.~\ref{fig:mnist-precision}).
FP16/A16 halves packetized traffic and reduces modeled data-movement and service cycles to 54.5\% of FP32 while maintaining 98.40\% accuracy.
FP8/A16 reduces traffic by 75.0\% and these cycles to 28.7\% of FP32, with functional-bridge accuracy changing from 98.39\% to 98.28\%.
FP8/A8 produces the same traffic and modeled service cycles but reaches only 97.35\%; FP8/A16 has higher accuracy at the same measured traffic and service time.
Because compute timing is fixed across these profiles, the result supports accuracy, traffic, and transport-service conclusions rather than a claim of faster FP8 arithmetic.
\begin{figure}[t]
  \centering
  \includegraphics[width=\columnwidth]{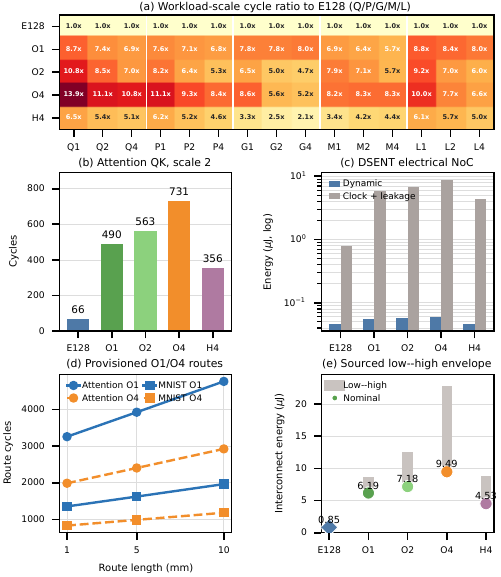}
  \Description{Five panels compare evaluated electrical, optical, and hybrid transport candidates across workloads, cycles, route length, and modeled energy.}
  \caption{Optoelectronic transport: local O4 route gains do not overturn E128's completion-time and modeled-energy lead.}
  \label{fig:optical-results}
  \vspace{-20pt}
\end{figure}
\subsection{Optoelectronic Transport Results}
\label{sec:opto-results}

Figure~\ref{fig:optical-results}(a) compares distinct provisioned transport architectures rather than a one-factor wavelength sweep.
E128 remains fastest across the reported workload--scale points, but the gap depends strongly on workload and traffic.
H4 ranges from \(\optoHybridCycleRatioRange\times\) the paired E128 cycles, while O1 ranges from \(\optoOneWaveCycleRatioRange\times\).
O2 outperforms O1 in \optoTwoWaveWinCount of 15 cases and O4 does so in \optoFourWaveWinCount of 15.
Because wavelength count, WDM stages, and interface provisioning change together, these results do not isolate wavelength capacity alone.

The representative Attention QK case in Fig.~\ref{fig:optical-results}(b) makes the absolute gap visible.
E128 completes in 66 cycles, while H4 is the fastest non-electrical design at 356 cycles and the pure-optical designs require 490--731 cycles.
The provisioned optical path does not close the gap for this workload; the experiment does not isolate bandwidth as the cause.

Figure~\ref{fig:optical-results}(c) shows why the energy result changes when electrical router costs are included.
All candidates retain the same 16-router and input-buffer footprint.
Under the imposed always-on DSENT model, clock and leakage dominate the electrical \ac{noc} cost, so longer optical runs accrue more energy even when they use the mesh less.
This result does not generalize to all electrical and photonic technologies.

Figure~\ref{fig:optical-results}(d) compares the evaluated O1 and O4 routes as physical length changes.
At 1~mm, O4 reduces Attention route service from 3,257 to 1,988 cycles (39.0\%) and MNIST service from 1,355 to 833 cycles (38.5\%).
The advantage persists at 10~mm, but this remains a comparison between two provisioned route implementations rather than a one-factor wavelength-capacity result.

Figure~\ref{fig:optical-results}(e) then includes all interconnect energy terms.
E128 has the lowest nominal combined energy at 0.85~\(\mu\)J, while H4 is the lowest nominal non-electrical design at 4.53~\(\mu\)J.
The low--high bands widen substantially for the optical designs because provisioned laser and tuning terms scale with execution time and lane count.
Consequently, the non-electrical ordering is sensitive to sourced device assumptions, although E128 remains lowest throughout the evaluated envelope.

Full-trace runs reproduce their event-log hashes; metrics-only and energy runs reproduce aggregate and manifest hashes.
These checks support repeatable comparison and event localization within the model, not silicon accuracy or causal inference.
For a \(32\times32\), one-million-packet case, metrics-only execution takes 8.32~s and 442~MiB; full tracing takes 63.08~s and writes a 3.92-GiB raw log.

\section{Limitations}
\label{sec:limitations}

\systemname's predictive accuracy depends on the fidelity of its component models and characterized parameters.
The framework can detect incompatible interfaces, units, and model bindings, but it cannot identify a physically inaccurate model that is internally consistent.
Cross-domain parameter calibration and fidelity validation therefore remain manual tasks.
Detailed event tracing helps diagnose discrepancies but increases runtime and storage costs.
\systemname is intended for controlled design comparisons under explicit models and assumptions, not as a replacement for circuit-level analysis or silicon measurement.

\section{Conclusion}
\label{sec:conclusion}

\systemname supports controlled heterogeneous-hardware comparison through checked interfaces, deterministic execution, and design-to-result traceability.
It matches selected Timeloop/Accelergy quantities, and its flit/VC kernel matches mapped BookSim2 event cycles in the tested \(4\times4\) cases.
The fixed-release optoelectronic study shows that faster local service need not reduce transport-completion time or modeled energy under the evaluated always-on model.
This result motivates system-level evaluation of heterogeneous interconnects.
\textbf{Artifact availability.} The \artifacturl{} provides source code, model inputs, experiment specifications, frozen evidence, and reproduction scripts for the reported results. It also includes additional experiments on analytical cross-checks, NoC oracle and congestion behavior, SCALE-Sim hold-outs, bottleneck attribution, mapping, precision, CIM accounting that are not shown in the paper.

\begin{acks}
This work is funded in part by the
\grantsponsor{nus}{National University of Singapore}{https://www.nus.edu.sg}
through the Microelectronics Seed Grant (FY2024);
and in part by
\grantsponsor{astar}{A*STAR}{https://www.a-star.edu.sg}
under the RIE2030 Energy-aware Accelerated Computing program
(Award \grantnum{astar}{H25-MSR3439}).
\end{acks}

\bibliographystyle{ACM-Reference-Format}
\bibliography{references}

\end{document}